%% file: sn-article.tex
\documentclass[final,5p,twocolumn]{elsarticle}

\usepackage[T1]{fontenc}

\usepackage{graphicx}
\usepackage{amsmath}
\usepackage{amssymb}
\usepackage{dcolumn}
\usepackage{nicefrac}
\usepackage[svgnames]{xcolor}
\usepackage{color}
\usepackage[activate={true,nocompatibility}]{microtype}
\usepackage[colorlinks]{hyperref}
\hypersetup{
    colorlinks=true,
    linkcolor=black,
    filecolor=black,
    citecolor=Navy,
    urlcolor=Navy,
    breaklinks=true
}

\usepackage{url}
\biboptions{sort&compress}

\journal{Physics Letters B}

\begin{document}

\begin{frontmatter}
\title{Probing the $N=40$ Shell Closure Near $^{60}$Ca with $g_{9/2}$ Particle-Hole Excitations}



\include{authors}

\begin{abstract}
A new microsecond isomer in $^{59}_{21}$Sc$_{38}$ has been observed by the decay of three coincident $\gamma$-ray transitions at the Facility for Rare Isotope Beams (FRIB), and a previously known isomer in $^{58}_{21}$Sc$_{37}$ is reinterpreted using $\gamma$-$\gamma$ coincidences. Both states are interpreted as neutron excitations across $N=40$ from the negative-parity $fp$ shell into the positive-parity $sdg$ shell, favoring occupation of the $g_{9/2}$. As such, they provide constraints on the size of the pair-correlation energies and $N=40$ gap near $^{60}_{20}$Ca$_{40}$, potentially the sole remaining double-magic nucleus to be discovered. The low-lying states of $^{59}$Sc are found to be consistent with horizontal-systematic expectations of particle coupling to a spherical core, and an empirical analysis of the two isomer energies is consistent with a weak $\sim 2.5$-MeV sub-shell closure. The experimental level schemes are also compared to the results of shell-model calculations with \textit{ab initio} and semi-empirical interactions. Combined, one can conclude that (1) any potential $N=40$ sub-shell closure at $Z=20$ is weaker than that at $Z=28$ and (2) $^{61}$Ca should be bound.



\end{abstract}

\end{frontmatter}
The nuclear shell model has been a cornerstone of nuclear structure for the last 75 years. Foundational to the model are closed shells at proton and/or neutron numbers $2, 8, 20, 28, 50, 82$, and $126$ which are commonly known as the magic numbers~\cite{Mayer1949,Haxel1949}. 
Magic numbers are identified by single-particle energy gaps that are significantly larger than the pair-energy gaps, both of which are determined by differences in nucleon separation energies.
Double-magic nuclei, those with magic proton and neutron numbers, are particularly important. There are relatively few double-magic nuclei across the chart --- $^{4}$He, $^{16}$O, $^{40,48}$Ca, and $^{208}$Pb for stable nuclei; $^{56,78}$Ni~\cite{Davies1968,Nann1974,Olivier2017,Xu2014,Welker2017,Taniuchi2019} and $^{100,132}$Sn~\cite{Radford2005,Jones2010,Allmond2014,Auranen2018,Karthein2024} for radioactive nuclei. $N=40$ is often considered a ``sub-shell'' closure, which leads to double-magic nuclei of $^{68}$Ni~\cite{Sorlin2002} and potentially $^{60}$Ca. Determining the nature of $^{60}$Ca and the onset of the neutron drip line is now a major goal of modern radioactive beam facilities \cite{Gade2024,Brown2025}.




\par%
In addition to the ``standard'' magic numbers, new sub-shell closures at $N=32, 34$ in the Ca ($Z=20$) isotopes have been proposed~\cite{Huck1985,Beiner1975}. Such sub-shell closures are smaller in size compared to those at traditional magic numbers. Much effort has gone into quantifying the magicity of $^{52,54}$Ca and surrounding isotopes~\cite{Prisciandaro2001,Liddick2004,Rejmund2007,Brown2013,Steppenbeck2013,Leistenschneider2018,Ma2019,Chen2019,Xu2019,Michimasa2020,Koiwai2022,Enciu2022,Porter2022,Li2024,Ogunbeku2025}. The new shell closures can be explained by the migration of the $\nu 0f_{5/2}$ orbital to higher energies as protons are removed from Ni (see Fig.~5 of Ref.~\cite{Otsuka2020}), leaving gaps between the $\nu p_{3/2}$, $\nu p_{1/2}$, and $\nu 0f_{5/2}$ orbits at $Z=20$. The Ca isotopes are quite remarkable in that they have four, possibly five, double-magic isotopes accessible for experimental study ($^{40,48,52,54}$Ca, and possibly $^{60}$Ca). Further, large-scale shell model calculations can now span several major shells~\cite{Lenzi2010,Coraggio2011,Coraggio2020,Caurier2001} in this region of the nuclear chart, permitting a close coupling of experimental and theoretical efforts. 


\par%
As experimental efforts reach towards $^{60}$Ca~\cite{Tarasov2018} --- potentially the sole remaining doubly magic nucleus that can be experimentally accessed --- a major question is the energy spacing of the $\nu 0g_{9/2}$ orbital relative to the next-lowest $\nu 0f_{5/2}$. This spacing determines whether $^{60}$Ca is doubly magic or not, as well as the location of the neutron drip line beyond $^{60}$Ca~\cite{Coraggio2020}. The region is ideal for tests of a wide variety of theories --- mean-field, shell-model, and \textit{ab initio} approaches can all be applied. However, there is presently little consensus on the question of the double-magicity of $^{60}$Ca and even less regarding the location of the drip line for the Ca isotopes~\cite{Meng2002,Lenzi2010,Hagen2012,Holt2014,Hergert2014,Neufcourt2019,Stroberg2021,Chen2023,Li2023, Coraggio2024, Gade2024, Hu2025}. Precise mass measurements for an empirical measure of the $N=40$ gap size, which includes $^{61}$Ca, are not presently possible. Therefore, experimental evidence relating to the excitation energy of the $\nu 0g_{9/2}$ orbital relative to the $fp$ orbits are required. 

\par%
In this letter, we present the discovery of a new $\mu$s isomer in $^{59}$Sc, which we interpret as a $\nu f_{5/2}^{-3} g_{9/2}^{+1}$ (one particle, three hole) excitation relative to $^{60}$Ca. Additionally, we re-interpret a previously reported isomer in $^{58}$Sc as a $\nu f_{5/2}^{-4} g_{9/2}^{+1}$ (one particle, four hole) excitation. The energies of the isomers directly relate to the $f_{5/2}$-$g_{9/2}$ spacing and the size of the pair-correlation energies near $^{60}$Ca, providing a measure of the $N=40$ gap size and powerful constraints on state-of-the-art theory.


\par%
The experiment was conducted at the Facility for Rare Isotope Beams (FRIB), using the FRIB Decay Station initiator (FDSi)~\cite{FDSi1,FDSi2,Allmond2025}. A primary beam of $^{82}$Se at \mbox{$\sim 215$}~MeV/nucleon was incident on a 5-mm thick $^{12}$C target. The Advanced Rare Isotope Separator (ARIS)~\cite{ARIS} was used to select a beam cocktail of fully stripped ions centered around $^{54}$K, which included $^{58,59}$Sc ions (see Fig. 1 in Ref.~\cite{Ong2026}). The cocktail was implanted into segmented yttrium orthosillicate (YSO) detectors located at the first and second focal points of the FDSi~\cite{IMPLANT}. At the first focal point, 11 HPGe Clover detectors made up the DEcay Germanium Array initiator (DEGAi) to detect $\gamma$ rays with high resolution. At the second focal point, the Modular Total Absorption Spectrometer (MTAS) was used to detect $\gamma$ rays with high efficiency~\cite{Karny2016,Karny2020}. The experimental setup was very similar to that used in Refs.~\cite{Crawford2022,Gray2023,Cox2024, Ogunbeku2025}. 

\par
\begin{figure}[t]
    \includegraphics[width=\columnwidth]{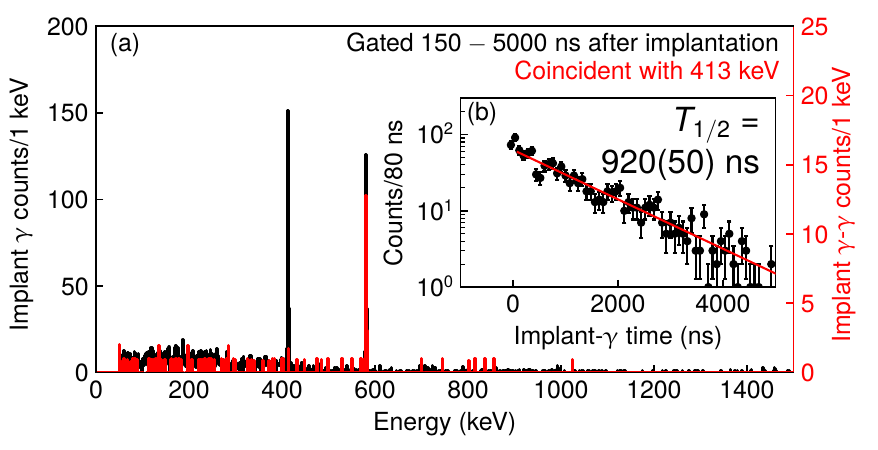}
    \caption{(a) $\gamma$-ray energy spectra from DEGAi showing (black) two delayed transitions in $^{58}$Sc, gated $150-5000$~ns after implantation, and (red) coincidence spectrum gated on the 413-keV transition. (b) Implant-$\gamma$ time distribution from gating on both $\gamma$ rays with a best-fit half-life of $T_{1/2}=920(50)$~ns.}\label{fig:sc58}
\end{figure}

%
Figure~\ref{fig:sc58} (a) shows $\gamma$ rays detected with DEGAi following implantation of $^{58}$Sc. The two $\gamma$ rays at 412.8(2)~keV and 580.9(2)~keV have previously been assigned to an isomeric state in Ref.~\cite{Wimmer2021}, which reports energies of 412.5(3) and 580.0(5), respectively. The implant-$\gamma$ time distribution in Fig.~\ref{fig:sc58}(b) gives an isomeric half-life of $T_{1/2} = 920(50)$~ns, consistent with the previously reported $T_{1/2}=1120(190)$~ns~\cite{Wimmer2021}. Ref.~\cite{Wimmer2021} presents two possible level schemes, both of which have the two $\gamma$ rays in parallel. The $\gamma$-$\gamma$ coincidences obtained with DEGAi, see the red histogram in Fig.~\ref{fig:sc58}(a), clearly establish the two transitions in sequence, putting the isomer at a higher energy of 993.7(3)~keV. 8.5(4)$\%$ of the $^{58}$Sc beam was observed in the isomeric state at the implant position.

\begin{figure}[t]
    \includegraphics[width=\columnwidth]{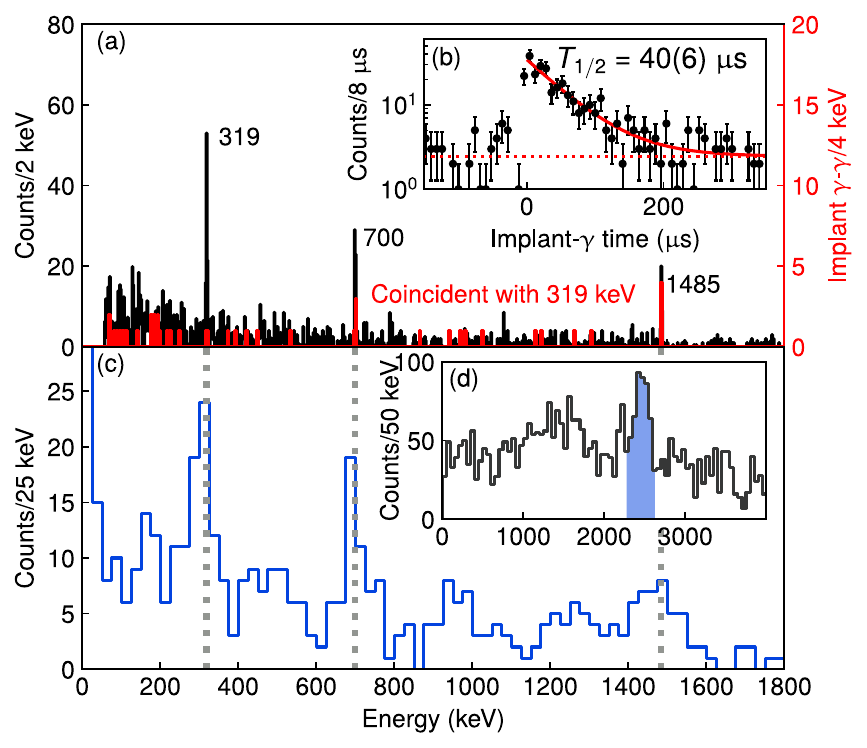}
    \caption{(a) $\gamma$-ray energy spectra from the DEGAi array, showing (black) three transitions following $^{59}$Sc implants and (red) 700-keV and 1485-keV $\gamma$ rays in coincidence with the 319-keV transition. (b) The implant-$\gamma$ time distribution formed by the 319-keV, 700-keV, and 1485-keV $\gamma$ rays in the DEGAi array with an exponential plus constant background fit using the maximum likelihood method. (c) Segment $\gamma$-ray spectrum from MTAS, gated on a total summed energy of $2.5$~MeV. (d) Sum spectrum from MTAS revealing a state at $\approx 2.5$~MeV. All spectra are gated on $2-100$~$\mu$s after the implantation of a $^{59}$Sc nucleus to minimize background contributions.}\label{fig:sc59_energy}
\end{figure}

\par%
Figure~\ref{fig:sc59_energy} shows $\gamma$ rays following implantation of $^{59}$Sc in (a) DEGAi and (c) MTAS. Three transitions are observed at $319.4(2), 700.0(2)$, and $1485.3(3)$~keV, all in coincidence with one another. Correspondingly, MTAS shows evidence for a state at $\sim 2500$~keV in its sum spectrum, Fig.~\ref{fig:sc59_energy}(d). The implant-$\gamma$ time distribution from DEGAi is given in Fig.~\ref{fig:sc59_energy}(b) with a log-likelihood fit of $T_{1/2} = 40(6)$~$\mu$s. As a result of the DEGAi coincidences and MTAS summed energy, we assign these transitions to an isomeric state at $2504.7(4)$~keV. 6.3(10)$\%$ of the $^{59}$Sc beam was observed in the isomeric state at the implant position.


\begin{figure}[th]
    \includegraphics[width=\columnwidth]{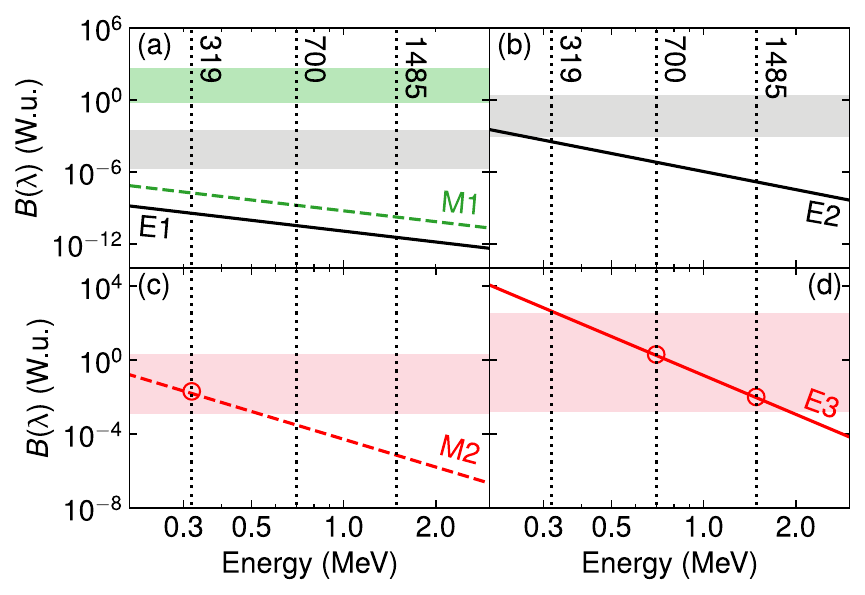}
    \caption{Transition energy versus reduced transition probabilities for $^{59}$Sc isomer with a half-life of 40(6) $\mu$s. The shaded regions are regional expectations for each multipolarity \cite{ENSDF} and the vertical lines are the three observed transitions. Possible scenarios are marked by red circles.} 
    \label{fig:multipolarity}
\end{figure}

\par%
The possible multipolarities for the $^{59}$Sc isomer are explored in Fig.~\ref{fig:multipolarity}. The reduced transition strengths necessary to reproduce the observed $40(6)$~$\mu$s half-life are plotted as a function of $\gamma$-ray energy. The shaded horizontal regions correspond to empirical limits determined by the distribution of known transition strengths for nuclei with $40 \leqslant A \leqslant 80$~\cite{ENSDF}. Figure~\ref{fig:multipolarity} (a) clearly rules out $E1$ and $M1$ transitions, which would lead to half-lives several orders of magnitude lower than observed. $E2$ transitions are also ruled out by Fig.~\ref{fig:multipolarity} (b), though a very hindered low-energy transition should be considered. 

\par%
In the absence of a $N=40$ gap between $f_{5/2}$ and $g_{9/2}$, core-excited states based on $(g_{9/2})^n$ are possible, which would extend the yrast sequence up to $23/2^{-} (8^+ \otimes f_{7/2})$. This could produce a seniority isomer with a hindered $E2$ transition between the $8^+$ and $6^+$ multiplet members. However, systematics on $(g_{9/2})^n$ seniority isomers from $^{70-76}$Ni~\cite{Pftuzner1997,Grzywacz1998,Lewitowicz1999,Chiara2011,Soderstrom2015,Mazzocchi2005,Rajabali2014}, $^{96,128}$Pd~\cite{Grawe1983,Myalskia2007,Watanabe2013,Park2017}, and $^{98,130}$Cd~\cite{Park2017,Blazhev2004,Gorska1997,Grzywacz1997,Jungclaus2007,Jungclaus2024} suggest that there would be four observed transitions with the smallest between 76-200 keV. The effective detection limit for a fourth transition with the same intensity at low energy is $\approx 50$~keV; determined from observations of low-energy $\gamma$ rays in other nuclei. The $E2$ strengths for all of these $8^+$ $g_{9/2}$ seniority isomers are $\approx 0.2-5$~W.u., requiring an unobserved $\gamma$ ray of $\leqslant 78$ keV in $^{59}$Sc. Further, a recent ground-state half-life study that extended up to $^{58}$Ca and $^{61}$Sc demonstrated a distinct kink at $N=34$, followed by a smooth trend, which is consistent with a $fp$ model space and $f_{5/2}$ filling up to $N=40$ \cite{Ong2026}. In addition, a seniority isomer in $^{59}$Sc would not provide an explanation for a low-lying isomer in $^{58}$Sc. 
Consequently, a hindered $E2$ transition is not strongly supported as the origin of the $40(6)$-$\mu$s isomer.


\par%
Two possibilities for the isomeric transition remain: an $M2$ transition depopulating through the 319-keV transition, or an $E3$ transition depopulating through either the $700$-keV or $1485$-keV transitions (a 319-keV $E3$ would require $B(E3) \approx 400 $~W.u.). These fall within the bounds of empirical expectations for the region, see Fig.~\ref{fig:multipolarity} (c) and (d). Note that both these possibilities require a change in parity: thus we can firmly conclude that the isomeric state has positive parity in contrast to the $7/2^{-}$ ground state. 

\par%
Next we turn to angular momentum considerations. From a simple angular-momentum coupling perspective, we expect a multiplet of states near $E(2^+; {^{58}\mathrm{Ca}})\approx 1-1.5$~MeV with $J^{\pi} = (3/2^{-}...11/2^{-})$, well below the isomeric energy $E_x = 2.505$~MeV. Thus, if the isomeric state has $J^{\pi} \leqslant 13/2^{+}$, a fast $E1$ transition would depopulate the state, leading to a shorter half-life. If $J^{\pi} = 15/2^{+}$, an $M2$ transition to the $11/2^-$ multiplet member would cause a long half-life, but only two sequential $\gamma$ rays would result. Therefore, the isomer must have $J^{\pi} \geqslant 17/2^{+}$.

\par%
We can now consider possible origins of the parity change. The first possibility is proton 2p-1h excitations from the $\pi sd$ shell below $Z=20$, which could produce weakly deformed $1/2^+$, $3/2^+$, and $5/2^+$ rotational band heads that coexist with the nominal spherical configurations. However, these are all low angular-momentum configurations, and thus this can be rejected as an explanation (see above). Any high angular-momentum states built on these deformed configurations would prefer in-band decays to the low-spin band heads. Next, we consider excitations across $N=40$ to the $\nu d_{5/2}$ orbit. The resulting $\nu$1p-3h states, coupled to $\pi f_{7/2}$ with a maximum spin of $17/2^+$, could form an isomeric candidate with the decay sequence $17/2^+ \xrightarrow{M2} 13/2^- \rightarrow 11/2^- \rightarrow 7/2^-$. The $13/2^{-}$ state would be a $[\pi f_{7/2} \otimes (f_{5/2})^{-2}_{4^+}]$ configuration; this does require that the state with $J^{\pi} = 15/2^{-}$, $[\pi f_{7/2} \otimes (f_{5/2})^{-2}_{4^+}]$ (which should be at a similar energy) is higher or degenerate with the $17/2^{+}$ to avoid depopulation by a fast $E1$ transition. In addition, this explanation does not lead to an isomer in $^{58}$Sc. Finally, an alternate de-excitation path $17/2^+ \xrightarrow{M2} 13/2^- \rightarrow 9/2^- \rightarrow 7/2^-$ would be competitive, resulting in two new $\gamma$ rays $13/2^- \rightarrow 9/2^- $ and $9/2^- \rightarrow 7/2^-$, which are not observed. For these reasons, this explanation is not preferred.

\par%
Neutron excitations across $N=40$ into the $g_{9/2}$ is the final possibility. The extra angular momentum provided by the $\nu g_{9/2}$ orbital above $N=40$ allows the formation of a $19/2^{+}$ state with leading configuration of $[\nu (f_{5/2})^{-3} (g_{9/2})^{+1} \otimes \pi f_{7/2}]$. This decays with a sequence of $19/2^+ \xrightarrow{M2} 15/2^- \rightarrow 11/2^- \rightarrow 7/2^-$, with $M2$ strength $B(M2; 19/2^+ \rightarrow 15/2^-) = 0.39(6)$~$\mu_N^2\mathrm{fm}^2$ [$0.0155(23)$ W.u.]. There are no alternate decay branches possible from the $19/2^{+}$ isomer. It also provides a natural explanation for the isomer in $^{58}$Sc (see below).

\par
\begin{figure}[th]
    \includegraphics[width=\columnwidth]{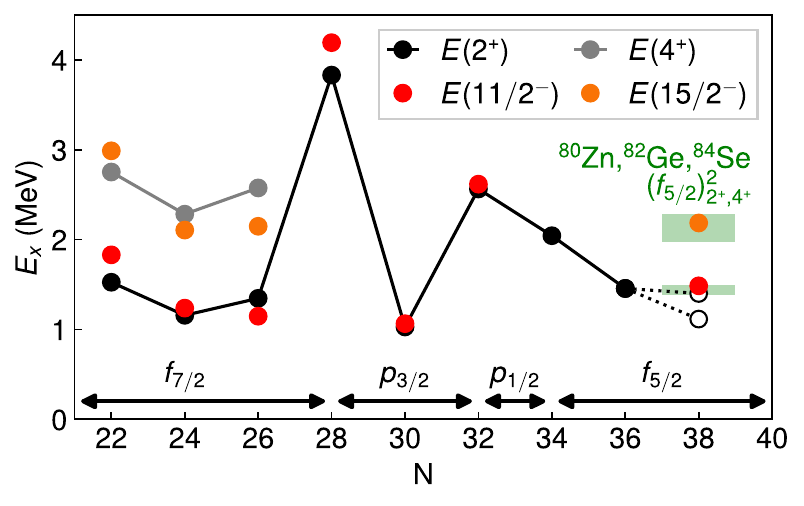}
    \caption{The spin-aligned $11/2^-, 2^+ \otimes f_{7/2}$ multiplet member closely tracks the semi-magic core $2^+$ energy~\cite{Bhattacharyya2009, ENSDF}. The $2^+$ assignment in $^{58}$Ca was tentatively assigned 1115 keV but a second peak was observed at $\sim1400$ keV \cite{Chen2023}, comparable to the $2^+$ energy of $^{56}$Ca and 1485-keV peak presently observed in $^{59}$Sc. The $2^+$ and $4^+$ $(f_{5/2})^n$ systematics of $^{80}$Zn, $^{82}$Ge, and $^{84}$Se~\cite{Shiga2016, Cortes2018, ENSDF} are shown for comparison since the $4^+$ is unknown in $^{56-58}$Ca. The $11/2^-$ and $15/2^-$ assignments in $^{59}$Sc are consistent with expectations of $2^+ \otimes f_{7/2}$ and $4^+ \otimes f_{7/2}$ spherical configurations.}\label{fig:yrast}
\end{figure}

%
The ordering of the transitions cannot be determined unambiguously in the present work. However, systematic trends across the Ca isotopic chain and comparisons with other $(f_{5/2})^n$ nuclei can provide insight into the most likely possibility. If we adopt the first transition as an $M2$, this means the 319-keV transition must depopulate the isomer. The ordering of the 700- and 1485-keV transitions is less clear. However, Figure~\ref{fig:yrast} shows there is a strong correspondence between $E(2^{+}; \mathrm{Ca})$ and $E(11/2^{-}; \mathrm{Sc})$. There are two possibilities for $E(2^{+}; {^{58}\mathrm{Ca}})$ given in Ref.~\cite{Chen2023}; one at 1115(34)~keV and the other at $\approx 1400$~keV. Since both of these are closer to 1485 than 700, we adopt the 1485-keV state as the $11/2^-$. This also fits excellently with $E(2^{+})$ and $E(4^{+})$ expectations from $^{56}$Ca, ${^{80}\mathrm{Zn}}, {^{82}\mathrm{Ge}}$, and ${^{84}\mathrm{Se}}$, which are other $(f_{5/2})^{n}$ configurations (see green regions in Fig.~\ref{fig:yrast})~\cite{Shiga2016, Cortes2018, ENSDF}. 
There is another less likely option for the transition ordering, e.g., $21/2^{+} \xrightarrow{700, E3} 15/2^{-} \xrightarrow{319} 11/2^{-} \xrightarrow{1485} 7/2^{-}$, where $21/2^+$ is the maximum aligned $[\nu (f_{5/2})^{-3} (g_{9/2})^{+1} \otimes \pi f_{7/2}]$ configuration. High-$J$, yrast assignments are consistent with the observed isomeric ratios~\cite{Pfutzner2002,Gladnishki2004,Bowry2013}. 
Nonetheless, the crucial facts that the following discussion is based on remain: (a) a parity change is required between the isomer and next-lowest state; (b) this parity change is the result of neutron excitations across $N=40$ into either the $g_{9/2}$ or $d_{5/2}$; (c) the two lower excited states represent couplings to the $2^{+}$ and $4^{+}$ of the $^{58}$Ca core, respectively, with increasing angular momentum; and (d) the isomer energy is $2.505$ MeV and sensitive to the $N=40$ gap. 

\par
The isomeric state in $^{58}$Sc may be considered as coupling an odd proton to a $^{57}$Ca core. The $[^{57}\mathrm{Ca}(5/2^-) \otimes \pi f_{7/2}]_{I^+}$ coupling results in a multiplet of states with $I^{\pi} = 1^+...6^+$. However, an isomeric state that decays by an $M2$ transition can be generated by introducing the $9/2^+$, $\nu$1p-4h state in $^{57}$Ca, namely $[\nu (f_{5/2})^{-4} (g_{9/2})^{+1} \otimes \pi f_{7/2}]_{I^{-}}$, which would lead to excited states with $I^{\pi} = 1^-...8^-$. This would then support an isomer with an $8^- \rightarrow 6^+ \rightarrow 5^+,4^+$ decay sequence. If the isomer decays by the 580-keV transition, $B(M2; 8^- \rightarrow 6^+) = 0.85(5)$~$\mu_N^2\mathrm{fm}^2$ [$0.0343(19)$ W.u.]. If by 413 keV, $B(M2; 8^- \rightarrow 6^+) = 4.63(25)$~$\mu_N^2\mathrm{fm}^2$ [$0.187(10)$ W.u.]. Depending on the order of the $[\nu f_{5/2}\otimes \pi f_{7/2}]_{1^+\ldots6^+}$ multiplet members, where spins $2-5$ should be lowest, the final $5^+$, $4^+$ state of the decay sequence could be the ground state or a $\beta$-decaying isomer that is nearly degenerate with the ground state.  



\begin{figure}[t]
    \includegraphics[width=\columnwidth]{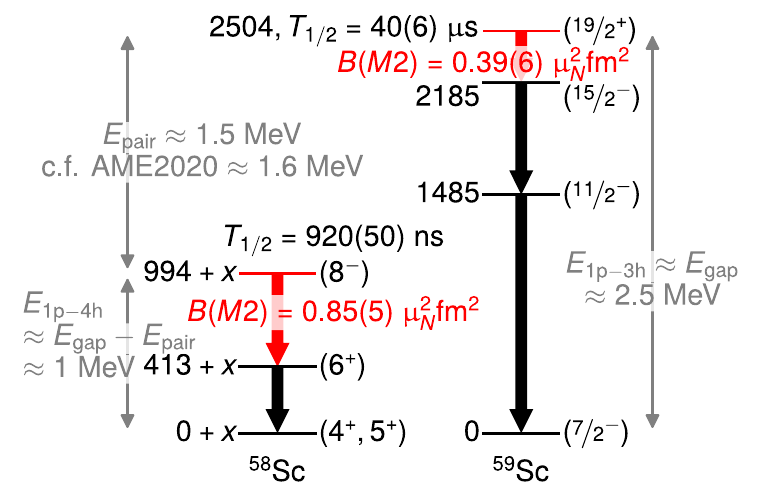}
    \caption{Adopted level schemes for isomers in $^{58,59}$Sc. Both isomers involve particle-hole excitations from the $\nu f_{5/2}$ orbital to the $\nu g_{9/2}$ orbital, and, as such, are related semi-empirically to the gap and pair energies. The $^{58}$Sc energies could be shifted by $x$, which is expected to be small, and the order of the two $^{58}$Sc transitions could be reversed; see text for more details. }\label{fig:sc_levelschemes}
\end{figure}

\par
The suggested partial level schemes for $^{58,59}$Sc, based on the arguments above, are shown in Fig.~\ref{fig:sc_levelschemes}. A simple semi-empirical view gives insight into the $N=40$ gap size near $^{60}$Ca. The gap energy can be approximated by the $\nu$1p-3h energy, and thus $E_{\mathrm{gap}} \approx E(19/2^+) \approx 2.5$~MeV. i.e., the isomer energy (core excitation) is approximately the $^{61}$Ca ground-state energy relative to $^{58}$Ca. The $8^-$ isomer energy corresponds to the difference between the gap and pair-correlation energies, since an additional neutron (hole) pair is present in the 1p-4h configuration. i.e., the isomer energy is approximately the $^{61}$Ca ground-state energy relative to $^{57}$Ca. Thus $E_{\mathrm{gap}} - E_{\mathrm{pair}} \approx E_x(8^-) \approx 1$~MeV. This indicates that $E_{\mathrm{pair}} \approx 1.5$ MeV, consistent with ground-state mass differences from the Ca isotopes~\cite{Wang2021}. The semi-empirical view suggests a weak sub-shell closure for calcium at $N=40$, comparable to those at $N=32,34$ but smaller than $N=40$ at $^{68}$Ni. The empirical correlation and estimate works well for spherical configurations with little to no quadrupole correlation energy. For instance, using the mass derived pair and gap energies of Ref.~\cite{Wang2021}, the 1p-2h $5/2^-$ state in $^{53}$Ca (i.e., neutron excitation across $N=34$ sub-shell gap) is estimated to be 1890 keV and the excited state is experimentally observed at 1753 keV~\cite{Chen2019, Steppenbeck2013, Steppenbeck2013_2}; the 1p-2h $3/2^-$ state in $^{47}$Ca (i.e., excitation across $N=28$) is estimated to be 1907 keV and it is experimentally observed at 2014 keV~\cite{ENSDF}; and the 1p-2h $9/2^+$ state in $^{67}$Ni (i.e., excitation across $N=40$ at $Z=28$) is estimated to be 641 keV and it is experimentally observed at 1007 keV~\cite{ENSDF}.

\par
Several shell-model calculations were explored for comparison to the experimental data and empirical interpretation. These include (a) the microscopic ``SM1'' calculation, which used an effective shell-model Hamiltonian constructed within the framework of the many-body perturbation approach starting from chiral nucleon-nucleon (NN) plus three-nucleon (3N) potentials~\cite{Coraggio2020,Coraggio2021} in the $\pi fp, \nu fpg_{9/2}$ model space; (b) the microscopic ``VS-IMSRG'' calculation~\cite{Stroberg2019,Miyagi2022,Stroberg2017}, using the 1.8/2.0 (EM) interaction~\cite{Hebeler2011,Entem2003} with the imsrg++ code~\cite{imsrg} in the $\pi fp ,\nu f_{5/2}pg_{9/2}$ model space; (c) the empirically adjusted ``LNPS''~\cite{Lenzi2010, Ceulemans2025} interaction in the $\pi fp, \nu f_{5/2}pg_{9/2}d_{5/2}$ model space, using an additional adjustment in the present study to the $J=0$ $\nu f_{5/2}$-$\nu g_{9/2}$ two-body matrix element (TBME) to re-normalize the calcium ground-state energies; and (d) a new semi-empirical interaction ``CA60-a'' constrained in part by the present isomer energies. All of the diagonalizations were performed with KSHELL~\cite{KSHELL}. The two \textit{ab initio} models offer pure predictions with no parameters adjusted to regional data. The two semi-empirical interactions are constrained by regional data; LNPS is primarily constrained to data along $N=40$, and the new CA60-a interaction is primarily constrained to data along $Z=20$.

\par
The ``CA60-a'' Hamiltonian is designed for a model space with a fixed number of neutron excitations across $N=40$. This truncation is analogous to the use of the FSU Hamiltonian~\cite{Lubna2019} in the region of the $N=20$ island of inversion with a fixed number of neutrons excited across $N=20$~\cite{Lubna2020,Brown2022}.
This truncation allows for an assessment of the relative energies of the cross-shell excitations using modest configuration dimensions.
The Hamiltonian was obtained for a $\pi fp, \nu fp g_{9/2}d_{5/2}s_{1/2}$ model space using the many-body perturbation theory code of Hjorth-Jensen~\cite{HjorthJensen1995}. We used the N$^3$LO two-nucleon interaction and renormalized for short-ranged correlations using the $V_{\mathrm{lowk}}$ method with a cutoff of $\Lambda = 2.2$~fm$^{-1}$~\cite{Bogner2003} and $6\hbar\omega$ set of orbitals with $\hbar \omega = 9.96$~MeV. The core-polarization corrections were calculated in second-order with folded diagrams with intermediate states up to $4\hbar \omega$ excitation out of a $^{60}$Ca closed-shell configuration. We used an harmonic-oscillator single-particle spectrum with the model space orbitals placed in a group 10 MeV above the filled orbitals and 10 MeV below the empty orbitals. The two-body matrix elements (TBME) for the proton and neutron $fp$ orbitals were replaced by the $T=1$ TBME obtained with the recent UFPCA Hamiltonian~\cite{Magilligan2021} (empirically constrained by neutron-rich calcium data), and $T=0$ TBME from the GXPF1A Hamiltonian~\cite{Honma2005}. We used $0f_{7/2},0f_{5/2},1p_{3/2},1p_{1/2}$ single-particle energies (SPE) from the UFPCA Hamiltonian~\cite{Magilligan2021}, and adjusted the $\nu0g_{9/2}$ SPE to best reproduce the excitation energies of the isomers in $^{58,59}$Sc.


\begin{figure}[t]
    \includegraphics[width=\columnwidth]{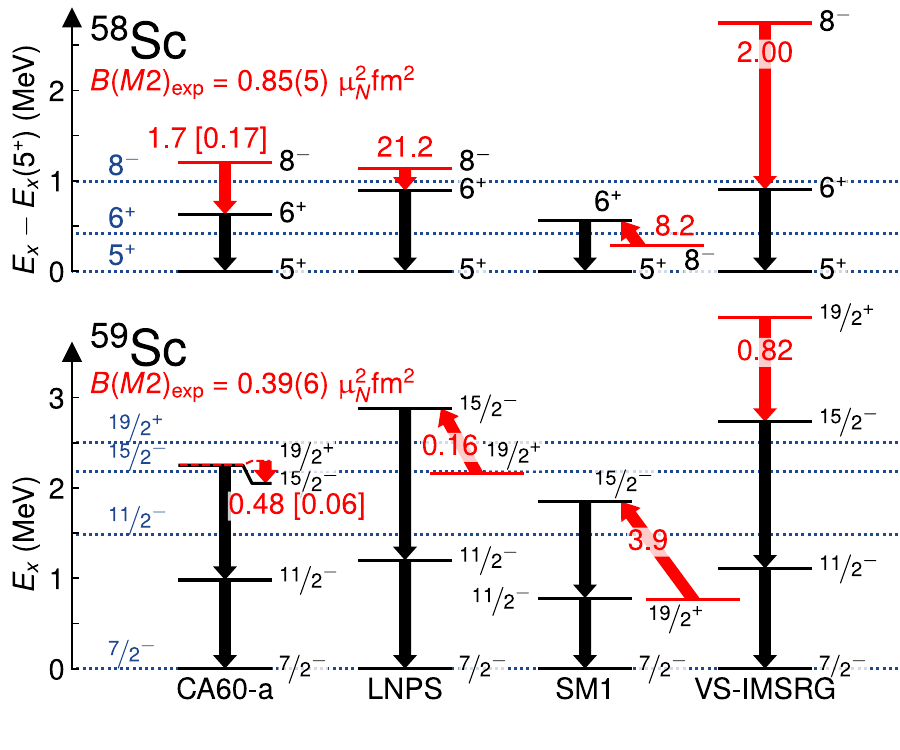}
    \caption{The proposed experimental levels of $^{58,59}$Sc are compared to semi-empirical and \textit{ab initio} shell-model calculations. Blue dotted lines indicate the experimental levels determined in the present work. Theoretical $B(M2)$ transition strengths in $\mu_N^2 \mathrm{fm}^2$ are shown with red numbers using bare or free gyromagnetic factors. For the ``CA60-a'' calculations, two sets of $B(M2)$ strengths are reported: those in brackets correspond to a closed $\nu f_{7/2}$ shell (see text).
   \label{fig:sc59_levels}
}
\end{figure}
\par
A comparison of all the shell-model calculations for $^{58,59}$Sc is given in Fig.~\ref{fig:sc59_levels}. The experimental levels are shown in dashed blue lines. The microscopic \textit{ab initio} interactions predict the opposite parity states arising from the $\nu sdg$ shell as too low (SM1, no $N=40$ closed shell) and too high (VS-IMSRG, $N=40$ closed shell). Both predict $17/2^+_1$ and $21/2^+_1$ states above $19/2^+_1$, all arising from $g_{9/2}$, but neither include the $d_{5/2}$ orbit as they predict it to be above $g_{9/2}$. Thus, they favor the $19/2^+$ state as the isomer. For clarity, only the opposite-parity $8^-_1$, and $19/2_1^+$ states (isomer candidates that would decay by $M2$) are shown. In contrast, both empirically adjusted interactions produce $8^-$ and $19/2^+$ states that fall between the \textit{ab initio} predictions and closer to the experimentally observed isomer energies, which is by design for the CA60-a interaction. 
The LNPS interaction predicts a $17/2^+$ state essentially degenerate with the $19/2^+$, and has the $\nu d_{5/2}$ slightly below the $\nu g_{9/2}$ (see Fig. 5 in Ref.~\cite{Ceulemans2025}). On the other hand, the CA60-a interaction requires the $\nu d_{5/2}$ to be above $\nu g_{9/2}$ by 0.85~MeV or more at $^{60}$Ca to preserve the isomeric character of the $19/2^+$; as expected, a $17/2^+$ isomer should result in four observed transitions (see earlier experimental discussion on $17/2^+$ versus $19/2^+$ assignment).
All of the theories under predict the experimental energy of the $11/2^-$, $2^+\otimes \pi f_{7/2}$ candidate (reflected in calculated $2^+$ energies that are closer to 1 MeV) , while VS-IMSRG and LNPS over predict the $15/2^-$, $4^+\otimes \pi f_{7/2}$ candidate. All of the calculations predict the $8^+ \otimes \pi f_{7/2}$ multiplets in $^{59}$Sc to be higher in energy than the observed isomer. 
The $11/2^{-}$, $2^+ \otimes f_{7/2}$ energy is sensitive to a combination of factors: the $f_{5/2}$ and $g_{9/2}$ TBMEs, the PN splitting strength (i.e., $\pi f_{7/2}$-$\nu f_{5/2}$ TBMEs), and the $N=40$ gap. The fact that the $11/2^{-}$ is too small in all calculations, which span a wide range of gap sizes, suggests that the former two are more likely responsible for the discrepancy.

\par
The calculated $B(M2)$ strengths are roughly the correct order of magnitude for hindered, $<0.2$~W.u.\ transitions. The reported values are with respect to bare gyromagnetic factors. Some of the differences between theories arise from the use of slightly different model spaces. For instance, CA60-a and SM1 contain $\nu f_{7/2}$ but the other two do not. If the $\nu f_{7/2}$ orbit is closed in CA60-a, the $B(M2)$ values decrease by an order of magnitude, highlighting the $M2$ sensitivity to $\nu f_{7/2}$-$\nu g_{9/2}$ and $\nu f_{5/2}$-$\nu g_{9/2}$ matrix elements. i.e., small components of the wavefunction can have a large impact on hindered $M2$ transitions. Other differences in the $B(M2)$ values arise from seniority mixing. The lack of quantitative agreement with respect to the hindered $B(M2)$ strengths is not unexpected for such limited and varying model spaces.

\begin{figure}[t]
    \includegraphics[width=\columnwidth]{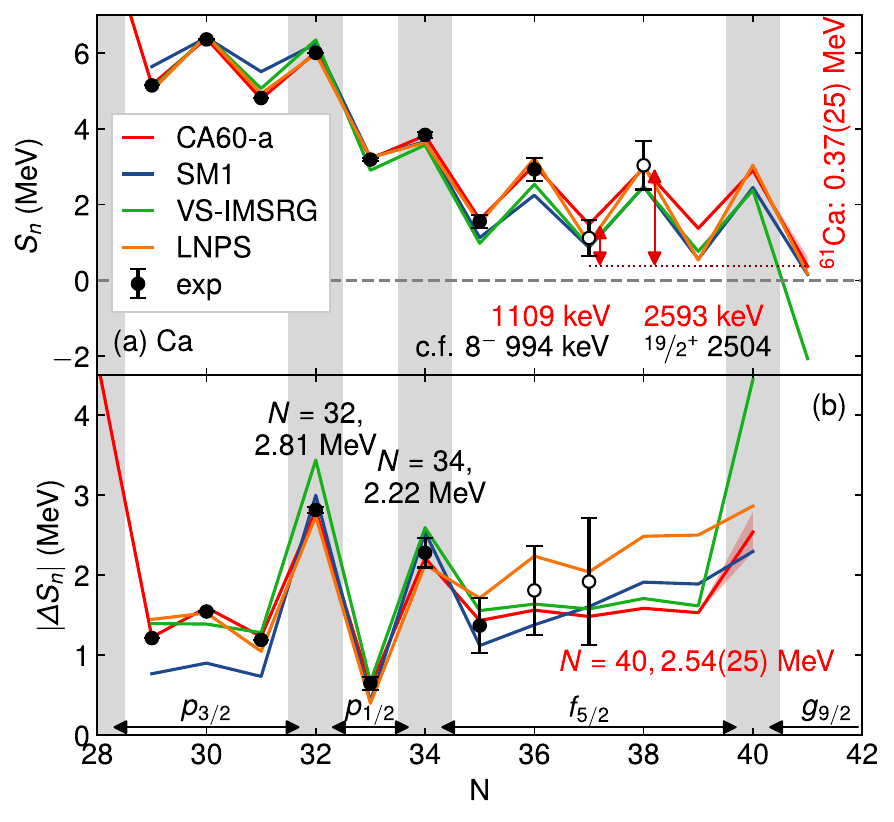}
    \caption{Neutron-separation energies and the change in those energies for the Ca isotopes. Sub-shell closures at $N=32, 34$, and $40$ are indicated. The red line is from the new CA60-a interaction, which has the $g_{9/2}$ orbital adjusted to best reproduce the isomers in $^{58,59}$Sc. Note that $S_n(^{58,59}\mathrm{Ca})-S_n(^{61}\mathrm{Ca}) \approx E_{\mathrm{isomer}}(^{58,59}\mathrm{Sc})$, indicated by the vertical double-sided red arrows, which is consistent with the schematic semi-empirical view. The experimental data are in black and come from the present study and Ref.~\cite{Wang2021}. Open circles correspond to mass-sheet extrapolations of $S_n$ values in Ref.~\cite{Wang2021}.}\label{fig:ca_neutron_sep}
\end{figure}

\par
%
The neutron separation energies from $^{48}$Ca to $^{61}$Ca, including the change in those energies, are provided in Fig.~~\ref{fig:ca_neutron_sep}. Ideally, the $|\Delta S_n|$ values are constant with increasing neutron number for pair gaps and locally increased for shell gaps (see spikes at $N=28$, 32, and 34). The CA60-a interaction reproduces the experimental evaluation \cite{Wang2021} well, and results in a sub-shell closure at $^{60}$Ca similar in magnitude to those at $N=32,34$, consistent with the empirical analysis that presumed spherical configurations. In addition, the new interaction is consistent with $^{61}$Ca being bound, $S_n = 0.37(25)$~MeV, in contrast to very recent \textit{ab initio} predictions with the new N$^3$LO$_{\text{Texas}}$ interaction \cite{Hu2025}. The uncertainty is determined by adjusting the single particle energy to reach exact agreement with the isomer energies in $^{58}$Sc and $^{59}$Sc. The LNPS interaction, which shows no shell closure at $N=40$, does have a relatively large ``pair gap'' at $N=40$, which has gradually increased from that at $N=35$. The lack of a closed shell at $N=40$ for SM1 is also apparent. In contrast, VS-IMSRG shows a strong shell closure, predicting $^{61}$Ca to be unbound. Essentially, $^{61}$Ca is bound in the absence of a large $N=40$ shell gap, e.g., $>3$ MeV.


\par
In summary, a new isomeric state in $^{59}$Sc has been reported, together with a reinterpretation of a previously reported isomer in $^{58}$Sc. 
These two states are interpreted as neutron excitations across $N=40$ into the $\nu sdg$ positive-parity shell from the $\nu fp$ negative-parity shell, favoring $g_{9/2}$ occupation and constraining the gap size and shell-model calculations in the $^{60}$Ca region. 
The results reveal both the utility and limitation of current ``ab initio'' predictions. A semi-empirical analysis of the two isomer energies, combined with a new semi-empirical interaction, CA60-a, yields a 2.5(3)-MeV, $N=40$ sub-shell closure at $^{60}$Ca, similar in magnitude to those at $N=32,34$ but smaller than the 3.206(6)-MeV gap at $^{68}$Ni$_{40}$. Further, it suggests that $^{61}$Ca is barely bound by a few hundred keV. In contrast, the LNPS interaction, which was not adjusted to the new isomer energies, predicts no shell closure at $N=40$ but, instead, a relatively large pair gap of 2.86 MeV. It too suggests that $^{61}$Ca is barely bound. Combined, one can firmly conclude that the $N=40$ pair or shell gap at $^{60}$Ca is $<3$ MeV and that the regional pair energies are between 1.5 and 3 MeV, giving confidence that (1) any potential $N=40$ sub-shell closure at $Z=20$ is weaker than that at $Z=28$ and (2) it should be possible in the near future to observe $^{61,62}$Ca for the first time.

This material is based upon work supported by the U.S. Department of Energy, Office of Science, Office of Nuclear Physics under Contract Nos.~DE-AC02-06CH11357 (ANL), DE-AC02-05CH11231 (LBNL), DE-AC52-07NA27344 (LLNL), DE-SC0020451 (Michigan State), DE-SC0014448 (Mississippi State), DE-AC05-00OR22725 (ORNL), DE-FG02-96ER40983 (UTK), and DE-SC0016988 (TTU). This material used resources of the Facility for Rare Isotope Beams (FRIB) Operations, which is a DOE Office of Science User Facility under Award Number DE-SC0023633. The publisher acknowledges the US government license to provide public access under the DOE Public Access Plan (\url{https://energy.gov/downloads/doe-public-access-plan}).
This work was also supported by the U.S. National Science Foundation under Grant Nos.~PHY-2012522 (FSU), PHY-2412343 (Mississippi State), PHY-2110365 (B.A.~Brown), PHY-2310078 (O.B.~Tarasov and B.M.~Sherrill), PHY-2209429 (H. Schatz), and PHY-2514797 (H. Schatz). The research was also sponsored by the U.S. Department of Energy, National Nuclear Security Administration under Award Nos.~DE-NA0003180 and DE-NA0003996 (Michigan State) and the Stewardship Science Academic Alliances program through DOE Award Nos.~DE-NA0003899 (UTK) and No.~DOE-DE-NA0003906 (Michigan State), and NSF Major Research Instrumentation Program Award No.~1919735 (UTK). 
This work was supported in part by the Deutsche Forschungsgemeinschaft (DFG, German Research Foundation) --- Project-ID 279384907 --- SFB 1245, as well as JST ERATO Grant No.~JPMJER2304, Japan and by JSPS KAKENHI Grant Numbers 25K07294, 25K00995, and 25K07330.
The VS-IMSRG calculations were in part performed with an allocation of computing resources at the J\"ulich Supercomputing Center. This research was supported in part by Australian Research Council grant DP210101201. 
S. Lyons and J. Davis were supported by the Laboratory Directed Research and Development Program at Pacific Northwest National Laboratory operated by Battelle for the U.S. Department of Energy
This research used resources of the Facility for Rare Isotope Beams, which is a DOE Office of Science User Facility.


\bibliography{Sc59_refs}

\end{document}

%% file: authors.tex
\author[ornl,utk]{T.~J.~Gray}
\author[ornl]{J.~M.~Allmond}
\author[llnl]{W.-J.~Ong}
\author[frib]{B.~A.~Brown}
\author[infn]{A.~Gargano}
\author[utk]{R.~Grzywacz}
\author[tud,gsi,mpik,ccsut]{T.~Miyagi}
\author[cnrs]{F.~Nowacki}
\author[ornl]{B.~C.~Rasco}
\author[frib,msu]{H.~Schatz}
\author[frib,msu]{B.~M.~Sherrill} 
\author[frib]{O.~B.~Tarasov}

\author[fsu]{S.~Ajayi}
\author[cmu,ibs]{H.~Arora}
\author[unc,tunl]{A.~D.~Ayangeakaa} 
\author[frib,msu]{H.~C.~Berg} 
\author[frib,msuchem]{J.~M.~Berkman}
\author[llnl]{D.~L.~Bleuel}
\author[frib,msu]{K.~Bosmpotinis}
\author[anl]{M.~P.~Carpenter}
\author[frib]{G.~Cerizza} 
\author[frib]{A.~Chester} 
\author[utk,ornl]{J.~M.~Christie}
\author[utk]{I.~Cox} 
\author[lbnl]{H.~L.~Crawford}
\author[pnnl]{J.~Davis}
\author[frib,msu]{A.~A.~Doetsch} 
\author[llnl]{J.~G.~Duarte}
\author[cmu]{A.~Estrade}
\author[uw]{A. Fija\l\text{kowska}}
\author[frib,msu]{C.~Frantzis}
\author[frib]{K.~Fukushima}
\author[frib,missu]{T.~Gaballah} 
\author[pnnl]{E.~C.~Good} 
\author[frib,msu]{K.~Haak} 
\author[tokyo]{S.~Hanai}
\author[llnl]{J.~T.~Harke}
\author[frib,msu]{C.~Harris}
\author[frib,msu]{A.~C.~Hartley} 
\author[frib]{M.~Hausmann}
\author[frib,msu]{K.~Hermansen} 
\author[triumf,mcgill]{J.~D.~Holt}
\author[llnl]{D.~E.~M.~Hoff}
\author[utk]{D.~Hoskins~III}
\author[frib,msu]{J.~Huffman}
\author[llnl]{R.~Jain}
\author[uw]{M.~Karny} 
\author[ornl]{T.~T.~King}
\author[utk]{N.~Kitamura}
\author[llnl]{K.~Kolos}
\author[frib]{E.~Kwan}
\author[ornl]{A.~Laminack}
\author[frib,msuchem]{S.~N.~Liddick}
\author[llnl]{B.~Longfellow}
\author[frib]{R.~S.~Lubna}
\author[pnnl]{S.~Lyons} 
\author[ornl]{A.~O.~Macchiavelli}
\author[utk]{M.~Madurga}
\author[frib,msuchem]{M.~J.~Mogannam} 
\author[llnl]{S.~Neupane}
\author[utk]{A.~Nowicki}
\author[llnl]{T.~H.~Ogunbeku}
\author[frib,msu]{G.~Owens-Fryar}
\author[missu]{J.~R.~Palomino}
\author[frib]{M.~Portillo}
\author[ttu]{M.~M.~Rajabali} 
\author[ohio]{A.~L.~Richard}
\author[frib]{I.~J.~Richardson}
\author[frib,msuchem,infn2]{E.~K.~Ronning}
\author[ucb]{G.~E.~Rose} 
\author[ornl]{T.~J.~Ruland}
\author[ornl]{K.~P.~Rykaczewski}
\author[llnl]{N.~D.~Scielzo}
\author[frib]{D.~P.~Scriven}
\author[anl]{D.~Seweryniak}
\author[utk]{K.~Siegl}
\author[utk]{M.~Singh}
\author[frib,msu]{A.~Spyrou} 
\author[uw,lsu]{M.~Stepaniuk}
\author[anu]{A.~E.~Stuchbery}
\author[llnl]{A.~Sweet}
\author[fsu]{V.~Tripathi}
\author[frib,msu,regina]{A.~Tsantiri} 
\author[frib]{S.~Uthayakumaar}
\author[maryland]{W.~B.~Walters}
\author[frib,msu]{S.~Watters}
\author[hil]{M. Wolinska-Cichocka}
\author[utk]{Z.~Y.~Xu}
\author[tokyo]{R.~Yokoyama}

\affiliation[ornl]{
organization={Physics Division, Oak Ridge National Laboratory},
city={Oak Ridge},
state={Tennessee},
postcode={37831},
country={USA}
}

\affiliation[utk]{
organization={Department of Physics and Astronomy, University of Tennessee},
city={Knoxville},
state={Tennessee},
postcode={37966},
country={USA}
}

\affiliation[llnl]{
organization={Lawrence Livermore National Laboratory},
city={Livermore},
state={California},
postcode={94550},
country={USA}
}

\affiliation[frib]{
organization={Facility for Rare Isotope Beams, Michigan State University},
city={East Lansing},
state={Michigan},
postcode={48824},
country={USA}
}

\affiliation[infn]{
organization={Istituto Nazionale di Fisica Nucleare, Complesso Universitario di Monte S. Angelo},
city={Napoli},
postcode={I-80126},
country={Italy}
}

\affiliation[tud]{
organization={Department of Nuclear Physics, Technische Universit\"at Darmstadt}, 
city={Darmstadt},
postcode={64289},
country={Germany}
}

\affiliation[gsi]{
organization={ExtreMe Matter Institute EMMI, GSI Helmholtzzentrum f\"ur Schwerionenforschung GmbH},
city={Darmstadt},
postcode={64291},
country={Germany}
}

\affiliation[mpik]{
organization={Max-Planck-Institut für Kernphysik, Saupfercheckweg 1},
city={Heidelberg},
postcode={69117},
country={Germany}
}

\affiliation[ccsut]{
organization={Center for Computational Sciences, University of Tsukuba},
addressline={1-1-1 Tennodai},
city={Tsukuba},
state={Ibraki},
postcode={305-8577},
country={Japan}
}

\affiliation[cnrs]{
organization={Universit{\'e} de Strasbourg, CNRS, IPHC UMR 7178},
postcode={F-67000},
city={Strasbourg},
country={France}
}

\affiliation[msu]{
organization={Department of Physics and Astronomy, Michigan State University},
city={East Lansing},
state={Michigan},
postcode={48824},
country={USA}
}

\affiliation[fsu]{
organization={Department of Physics, Florida State University},
city={Tallahassee},
state={Florida},
postcode={32306},
country={USA}
}

\affiliation[cmu]{
organization={Department of Physics, Central Michigan University},
city={Mount Pleasant},
state={Michigan},
postcode={48859},
country={USA}
}

\affiliation[ibs]{
organization={Center for Exotic Nuclear Studies, Institute for Basic Science},
city={Daejeon},
postcode={34126},
country={Republic of Korea}
}

\affiliation[unc]{
organization={Department of Physics and Astronomy, University of North Carolina at Chapel Hill},
city={Chapel Hill},
state={North Carolina},
postcode={27599},
country={USA}
}

\affiliation[tunl]{
organization={Triangle Universities Nuclear Laboratory, Duke University},
city={Durham},
state={North Carolina},
postcode={27708},
country={USA}
}

\affiliation[msuchem]{
organization={Department of Chemistry, Michigan State University},
city={East Lansing},
state={Michigan},
postcode={48824},
country={USA}
}

\affiliation[anl]{
organization={Physics Division, Argonne National Laboratory},
city={Argonne},
state={Illinois},
postcode={60439},
country={USA}
}

\affiliation[lbnl]{
organization={Nuclear Science Division, Lawrence Berkeley National Laboratory},
city={Berkeley},
state={California},
postcode={94720},
country={USA}
}

\affiliation[missu]{
organization={Department of Physics and Astronomy, Mississippi State University},
city={Mississippi State},
state={Mississippi},
postcode={39762},
country={USA}
}

\affiliation[pnnl]{
organization={Pacific Northwest National Laboratory},
city={Richland},
state={Washington},
postcode={99354},
country={USA}
}

\affiliation[uw]{
organization={Faculty of Physics, University of Warsaw},
postcode={PL-02-093},
city={Warsaw},
country={Poland}
}

\affiliation[tokyo]{
organization={Center for Nuclear Study, University of Tokyo},
city={Wako},
state={Saitama},
postcode={351-0198},
country={Japan}
}

\affiliation[triumf]{
organization={TRIUMF},
addressline={4004 Wesbrook Mall},
city={Vancouver},
state={British Columbia},
postcode={V6T 2A3},
country={Canada}
}

\affiliation[mcgill]{
organization={Department of Physics, McGill University},
addressline={3600 Rue University},
city={Montréal},
state={Quebec},
postcode={H3A 2T8},
country={Canada}
}

\affiliation[ttu]{
organization={Physics Department, Tennessee Technological University},
city={Cookeville},
state={Tennessee},
postcode={38505},
country={USA}
}

\affiliation[ohio]{
organization={Department of Physics and Astronomy, Ohio University},
city={Athens},
state={Ohio},
postcode={45701},
country={USA}
}

\affiliation[infn2]{
organization={Istituto Nazionale di Fisica Nucleare, Sezione di Padova},
postcode={I-35131},
city={Padova},
country={Italy}
}

\affiliation[ucb]{
organization={University of California, Berkeley},
city={Berkeley},
state={California},
postcode={94704},
country={USA}
}

\affiliation[lsu]{
organization={Department of Physics and Astronomy, Louisiana State University},
city={Baton Rouge},
state={Louisiana},
postcode={70803},
country={USA}
}

\affiliation[anu]{
organization={Department of Nuclear Physics and Accelerator Applications, Research School of Physics, The Australian National University},
state={ACT},
postcode={2601},
city={Canberra},
country={Australia}
}

\affiliation[regina]{
organization={Department of Physics, University of Regina},
city={Regina},
state={Saskatchewan},
postcode={S4S 0A2},
country={Canada}
}

\affiliation[maryland]{
organization={Department of Chemistry and Biochemistry, University of Maryland},
city={College Park},
state={Maryland},
postcode={20742},
country={USA}
}

\affiliation[hil]{
organization={Heavy Ion Laboratory, University of Warsaw},
postcode={PL-02-093},
city={Warsaw},
country={Poland}
}